\documentclass[acmsmall,nonacm]{acmart}
\usepackage{amsmath,amsthm}
\usepackage{mathtools}
\usepackage[bibliography=common]{apxproof}
\makeatletter
\AtBeginDocument{\let\ACM@origsection\section}
\makeatother

\title{New Compilation Lower Bounds for Lineages}

\author{Stefan Mengel}
\affiliation{\institution{Univ.~Artois, CNRS, Centre de Recherche en Informatique de Lens (CRIL)}\country{France}}
\email{mengel@cril.fr}
\author{Harry Vinall-Smeeth}
\affiliation{\institution{RWTH Aachen}\country{Germany}}
\email{vinall-smeeth@lics.rwth-aachen.de}



\newtheorem{claim}{Claim}

\newenvironment{claimproof}[1][\proofname]{\begin{proof}[#1]}{\end{proof}}

\newcommand{\Int}{\mathsf{Int}}

\renewcommand{\phi}{\varphi}
\renewcommand{\epsilon}{\varepsilon}

\DeclarePairedDelimiter\set{\lbrace}{\rbrace}

\DeclarePairedDelimiterX\setcond[2]{\{}{\}}{\mathchoice{\,}{}{}{}#1 \;\delimsize\vert\; #2\mathchoice{\,}{}{}{}}

\newcommand{\dDNNF}{\textsf{d-DNNF}}
\newcommand{\dD}{\textsf{d-D}}
\newcommand{\DNF}{\textsf{DNF}}

\newcommand{\OBDD}{\textsf{OBDD}}

\newcommand{\DNNF}{\textsf{DNNF}}

\newcommand{\decDNNF}{\textsf{dec-DNNF}}

\newcommand{\var}[1]{\mathsf{var}(#1)}
\newcommand{\varb}[1]{\mathsf{var}_{B}(#1)}
\newcommand{\cross}[1]{\mathsf{cross}(#1)}
\newcommand{\at}[1]{\mathsf{at(#1)}}

\newcommand{\prob}[1]{\mathbb{P}\!\left[#1\right]}

\newcommand{\expect}[1]{\mathbb{E}\!\left[#1\right]}

\newcommand{\RVI}{\mathcal{I}}
\newcommand{\RVIi}{\mathcal{I}_i}

\newcommand{\sign}[1]{\operatorname{sign}(#1)}
\newcommand{\ind}[1]{\mathbf{1}_{#1}}
\newcommand{\vect}[1]{\mathbf{#1}}
\newcommand{\tvect}[1]{\mathbf{#1}^{\top}}
\newcommand{\cutnorm}[1]{\lVert #1\rVert_{\square}}

\newcommand{\trace}[1]{\operatorname{trace}(#1)}
\newcommand{\cert}[1]{\mathsf{cert}(#1)}
\newcommand{\certb}[1]{\mathsf{cert^b}(#1)}

\begin{document}

\begin{abstract}
An important object in database theory is the \emph{lineage} of a query over a database, which intuitively encodes information about why a query result is non-empty.
In this paper we ask: for which conjunctive queries does this lineage have a polynomial sized representation as a {\dDNNF} circuit?
One reason for studying this is that we can perform  probabilistic query evaluation via weighted model counting on the lineage. Since the lineage is a {\DNF}, for which weighted model counting is hard, a natural approach -- known as grounded  inference -- transforms the lineage into a tractable circuit where weighted model counting can be done efficiently. The class {\dDNNF} is a very general such circuit class and includes classes such as {\OBDD} and {\decDNNF}, which have been previously studied in this setting. Thus, {\dDNNF} lower bounds show the limits of grounded inference.

It is known from previous work that if a query is hierarchical then its lineage always admits polynomial sized circuit representations and that, 
assuming $\mathsf{FP}\ne \mathsf{\#P}$, no other query has this property. Our main result is to make the lower bound unconditional, by proving a circuit lower bound against {\dDNNF}. A major barrier to proving this result, 
 was that no separation of {\DNF} and {\dDNNF} was known. Indeed this has been an open question for over 25 years. Our main technical contribution is to break through this barrier by demonstrating a lineage which has a quadratic-sized {\DNF} but such that any equivalent {\dDNNF} has exponential size. 
\end{abstract}

\maketitle
    
\section{Introduction}

The \emph{lineage} of a query over a database is a Boolean function that encodes which tuples contribute to the query being true on the database. In the case of (unions of) conjunctive queries, these lineages are {\DNF} formulas of size polynomial in the size of the database. One major application of lineages are probabilistic databases where the (weighted) model count of the {\DNF} formula is exactly the probability of the query being true on the input database.
Unfortunately, counting models of {\DNF} formulas is well known to be hard~\cite{Valiant79}. As a result probabilistic query evaluation is hard even for conjunctive queries. It has been a major line of work in database theory to characterize the queries that allow efficient probabilistic query evaluation, culminating in the celebrated dichotomy for unions of conjunctive queries~\cite{DalviS12}, for background see e.g.~the textbook~\cite{SuciuORK11} and the more recent survey~\cite{BroeckS17}.

A related line of work aims to understand which types of algorithms allow efficient probabilistic query evaluation. The algorithm in~\cite{DalviS12} works by 
\emph{lifted inference} which performs its computation at the relational level. An alternative is \emph{grounding} the problem by translating the input into the lineage {\DNF} formula and then running an off-the-shelf model counter on it. The dominant paradigm for such counters are based on the so-called DPLL-algorithm, see~\cite{GomesSS21}. Runtime lower bounds for this grounding approach can be shown by lower bounds on {\decDNNF} circuits, a class of Boolean circuits that have been introduced in the field of knowledge compilation~\cite{HuangD07}. This has been used to show that for probabilistic inference on UCQs lifted inference is strictly stronger than grounded inference~\cite{Beame0RS17}. In contrast, for CQs grounded inference even using a very restricted variant of DPLL, equivalent to {\OBDD}, as a counter, can already solve all tractable queries~\cite{OlteanuH08,DalviS07}. Overall, this has lead to the notion of \emph{query compilation} where one asks which classes of circuits allow efficient representations of lineages~\cite{JhaS13} which has since then been explored e.g.~in~\cite{DBLP:conf/pods/BovaS17,DBLP:journals/mst/AmarilliCMS20,Beame0RS17,DBLP:conf/pods/Monet20}.

Here, we consider a more general class of circuits than most previous work, so-called deterministic circuits in decomposable negation normal form (\dDNNF)~\cite{Darwiche01}. While those circuits generalise most other classes typically studied for query compilation and thus most positive results transfer to them~\cite{DarwicheM02}, there are no known lower bounds for them on lineages.
Thus, {\dDNNF} are in a sense on the frontier of query compilation. So far a major road block has been that it was not clear how to use determinism in showing lower bounds for {\dDNNF}. While there are by now many functions for which we know that they have no small \dDNNF, we mostly know this because we can show lower bounds for so-called \DNNF, a far more general class of circuits which does not admit tractable model counting~\cite{DarwicheM02}. In fact, the only function that we know separates the size of {\dDNNF} and {\DNNF} is a construction by Sauerhoff which admits a polynomial sized {\DNNF} but only exponential sized \dDNNF~\cite{Sauerhoff03,DBLP:conf/ijcai/BovaCMS16}. Since lineage expressions are {\DNF} and thus also {\DNNF}, showing {\dDNNF} lower bounds for them had so far been elusive because it had been an open problem for more than 25 years -- since the groundbreaking work of Darwiche and Marquis~\cite{DarwicheM01,DarwicheM02} -- to show any unconditional {\dDNNF} lower bound for \emph{any} {\DNF}, even when not restricting to lineages. 

We show the first {\dDNNF} lower bound for a {\DNF} formula, more specifically for the lineage of the query $H_0$, which has already played a prominent role in prior work on probabilistic databases~\cite{DalviS12,DBLP:conf/pods/DalviSS10,SuciuORK11}. Our result strengthens known lower bounds for $H_0$ that have been shown for restricted classes of {\dDNNF}~\cite{BeameL15,Beame0RS17}. We use our lower bound to give a stronger version of a dichotomy result for representations of lineages of CQs: it was already known that all \emph{hierarchical} CQs admit efficient representations~\cite{OlteanuH08} and that under standard complexity assumptions no other self-join free CQs have such representations. We show unconditionally that no non-hierarchical self-join free CQ has a small {\dDNNF} representation of its lineage. This generalises~\cite{BeameL15,Beame0RS17}, where similar results are shown for restricted classes of {\dDNNF}. In particular, it follows from our results that besides the classical DPLL algorithm also the newer knowledge compilation based approaches from~\cite{Darwiche11,CapelliCMMB26} fail to solve grounded inference for any non-hierarchical self-join free CQ.

We believe that our lower bound on $H_0$, along with our techniques for obtaining it, could have significance beyond the world of lineages. Firstly, as mentioned, a succinctness separation of {\DNF} from {\dDNNF} resolves an open problem in knowledge compilation. Moreover, our separation is exponential and on a monotone {3-\DNF} which is also in \emph{prime implicant form} and thus solves a stronger open problem from~\cite{DarwicheM02}. Secondly, because $H_0$ is a simple and natural function we can reduce from its hardness to the hardness of other functions. Our main result is obtained by giving an easy reduction from the hardness of $H_0$ to the hardness of all other self-join free non-hierarchical conjunctive queries. As a proof of concept that we can go beyond lineages, we also show how our results imply {\dDNNF} lower bounds against the $(s,t)$-reliability problem, a classical problem in counting complexity~\cite{valiant2026complexity}. See Appendix~\ref{ss:reliability} for details.

Our lower bound proof is based on three new ingredients: first, we show that the known connection between {\dDNNF} lower bounds and so-called \emph{combinatorial rectangles}~\cite{DBLP:conf/ijcai/BovaCMS16} can be strengthened by increasing the balance of those rectangles (Section~\ref{s:strong_balanced_cover}). With this in hand, our second ingredient is a combinatorial result on matchings that essentially allows us to restrict our problem to a variant of the well-known set-intersection problem (Section~\ref{s:crossing}). Finally, we show that this variant of the set intersection function, only admits exponential sized {\dDNNF}s (actually {\dDNNF}s of a restricted form, via our other ingredients it turns out this is good enough) (Section~\ref{s:lb_int}). To make the overall structure of the proof more transparent, we introduce our three ingredients in Section~\ref{s:mainResult} and show how they combine to yield our main lower bound before proving them in individual sections. Afterwards, in Section~\ref{ss:Prob-databases} we show how our lower bound on $H_0$ implies our main result on lineages.

 Before this, we should mention one very recent related result. Namely, that van Bremen and Pote have independently claimed a separation of {\DNF} and {\dDNNF}~\cite{van2026dnfs}. Their result differs from ours in several aspects: firstly, it only gives a quasi-polynomial, rather than exponential, separation of {\DNF} and {\dDNNF}. Secondly, the separated {\DNF} family does not encode a lineage nor is it a family of {$k$-\DNF} for any constant $k$. Finally, the result seems to follow also immediately the recent $\mathsf{VP} \neq \mathsf{VNP}$ breakthrough by Anthropic~\cite{claude2026vpvnp}. On the other hand, our proof is completely self-contained. Thus the methods used are completely different. One advantage of~\cite{van2026dnfs} is that in fact it works for {\dD}, a more general class of circuits that the {\dDNNF} in our paper.

\section{Preliminaries}

\paragraph*{Conjunctive Queries and Lineages}

We assume that the reader is familiar with the basics of conjunctive queries (CQs), see e.g.~\cite{ArenasBLMP21}. We write such queries in the form $q(\vec X) = \bigwedge_{i\in [r]} R_i(\vec X_i)$, where each $R_i$ is a relation symbol and the $\vec X_i$ are vectors of variables. We call each expression $R_i(\vec X_i)$ an \emph{atom} of the query and say that a CQ is \emph{self-join free} if every relation symbol in it appears in only one atom. We write databases as sets of atomic facts. The \emph{size} of a database is then the number of atomic facts it contains.

Consider a query $q(\vec X) = \bigwedge_{i\in [r]} R_i(\vec X_i)$. For every variable $x\in \vec X$, we define $\at{x}$ to be the set of atoms $R_i(\vec X_i)$ such that $x\in \ \vec X_i$. Then we say that $q$ is \emph{hierarchical} if and only if for every pair $x,y\in \vec X$, we have that either $\at{x} \cap \at{y} = \emptyset$ or $\at{x}\subseteq \at{y}$ or $\at{y}\subseteq \at{x}$.

\begin{example}\label{ex:qzero}
An important non-hierarchical query from the literature~\cite{DalviS12,DBLP:conf/pods/BerkholzKS17,Beame0RS17} is $H_0(x,y):= S(x)\land R(x,y)\land T(x)$: we have $\at{x} = \set{S(x), R(x,y)}$ and $\at{y} = \set{T(y), R(x,y)}$ which intersect but neither of them is included in the other.
\end{example}
Given a CQ $q(\vec X) = \bigwedge_{i\in [r]} R_i(\vec X_i)$ and a database $D$, we define the \emph{lineage} of $q$ over $D$ as follows: for every atomic fact $R(\vec t)$, we introduce a Boolean variable $x_{R(\vec t)}$. Then, for every vector $(R_i(\vec t_1), \ldots, R_r(\vec t_r))$ of facts from $D$ such that for all $i\in [r]$ we have $R_i(t_i) \in D$, we write $(R_i(\vec t_1), \ldots, R_r(\vec t_r))\models D$. Finally, the lineage of $q$ over $D$ is defined to be the {\DNF} formula
\begin{align*}
L(q,D):= \bigvee_{(R_1(\vec t_1), \ldots, R_r(\vec t_r))\models D} \bigwedge_{i\in [r]} x_{R_i(\vec t_i)}.
\end{align*}

\begin{example}\label{ex:lineage}
The most important lineage expression in this paper is the following. Let $H_0(x,y):= S(x)\land R(x,y)\land T(x)$ be as in Example~\ref{ex:qzero}. For every $n\in \mathbb N$, we define the database $D_n := \set{S(i), R(i,j), T(j)\mid i,j\in [n]}$. The lineage of $q_0$ over $D_n$ is then, up to renaming the Boolean variables to improve readability, the {\DNF}
\begin{align*}
L(H_0, D_n) = \bigvee_{i,j\in [n]} x_i\land z_{i,j}\land y_j.
\end{align*}
The function $L(H_0, D_n)$ is also called $h_0$ in the literature, and we will use the slightly modified notation $h_0^n$ to explicitly encode the parameter $n$ that controls the number of variables.
\end{example}

\paragraph*{Deterministic \DNNF}

We assume basic notions from Boolean circuits. In this work, we study so-called tractable subclasses of Boolean circuits emerging from the field of \emph{knowledge compilation} \cite{DarwicheM02}. In particular, we are interested in Boolean circuits in negation normal form (NNF) which are both \emph{decomposable} and \emph{deterministic}; we now define these notions.

A Boolean circuit in NNF over a set of variables $X$ is a circuit with fan-in two conjunction $(\wedge)$ and disjunction $(\vee)$ gates whose inputs are labelled with literals from $X$, so with variables or their negations. Such a circuit computes a Boolean function $f_C \colon \set{0,1}^X \to \set{0,1}$ in the usual way. We may also view $C$ as computing a set of assignments $X \to \{0,1\}$; formally we set $S(C) = f_C^{-1}(1)$. For $g$ a gate of an NNF we let $C_g$ denote the subcircuit of $C$ rooted at $g$. We let $\var{g} \subseteq X$ be the set of variables appearing in the labels of input gates of $C_g$. We sometimes also write $\var{C}$ for all variables appearing in $C$.

Suppose that $g$ is a $\wedge$-gate of an NNF $C$. Then we say that $g$ is \emph{decomposable} if $\var{c_1} \cap \var{c_2} = \emptyset$, where $c_1,c_2$ are the
inputs of $g$.
If every $\wedge$-gate of $C$ is decomposable then we say that $C$ is decomposable and write that $C$ is a {\DNNF}. 
Now let $g$ be an $\vee$-gate of an NNF $C$. Then we say that $g$ is \emph{deterministic} if $S(C_{c_1}) \cap S(C_{c_2}) = \emptyset$ where $c_1,c_2$ are the
children of $g$. If every $\vee$-gate of $C$ is deterministic, then we say that $C$ is deterministic. A deterministic {\DNNF} is called a {\dDNNF}.

\paragraph*{Probabilities.} We will need some basic facts about \emph{hypergeometric distributions}, see~\cite{Skala2013} for a very nice overview. We introduce this distribution with the following sampling model: consider a set of  $N$ balls out of which $M$ are white and the other $N-M$ are black. Now sample $\ell$ of the balls uniformly at random without replacement. Let $\mathcal K$ be the number of white balls we have sampled in this way. Then~$\mathcal K$ is said to be sampled according to a hypergeometric distribution with parameters $N,M$ and $\ell$. The expectation of $\mathcal K$ is
\begin{align}\label{eq:hyper_expectation}
\expect{\mathcal K} = \frac{M\ell}{N}.
\end{align}

We will use the fact that $\mathcal K$ is highly concentrated, as seen by the following tail bound first stated by Chvátal~\cite{Chvatal79}: let $t> 0$, then
\begin{align}\label{eq:hyper_tails}
\prob{\mathcal K \le \expect{\mathcal K} - t \ell} \le e^{-2t^2\ell}.
\end{align}

\paragraph*{Linear Algebra.}

We remind the readers of some basic facts from linear algebra. All vectors we consider are column vectors over the real numbers. All matrices we consider are square and have real entries. The \emph{(Euclidean) norm} of a vector $v = (v_1, \ldots, v_n)^\top \in \mathbb R^n$ is $\|v\|_2:= \sqrt{\sum_{i\in [n]} v_i^2}$. Given two vectors $v,u\in \mathbb R^n$, the \emph{Cauchy--Schwarz inequality} is
\begin{align*}
v^\top u \le \|v\|_2 \|u\|_2.
\end{align*}

A matrix $M\in \mathbb R^{n\times n}$ is called \emph{orthogonal}, if $M^\top M = M M^\top = I_n$ where $I_n$ is the identity matrix, i.e., the matrix that has as entries $1$ on the main diagonal and $0$ everywhere else. Multiplication with orthogonal matrices does not change the Euclidean norm of a vector, i.e.~for every $v\in \mathbb R^n$ and every orthogonal $M\in \mathbb R^{n\times n}$, we have $\|v\|_2 = \|Mv\|_2$. 

Given two matrices $A\in \mathbb R^{n\times n}, b\in \mathbb R^{m\times m}$, their \emph{Kronecker product} $A\otimes B$ is the $(mn\times mn)$ block matrix of the form
\begin{align*}
A\otimes B := \begin{pmatrix}
a_{1,1} B &\ldots &a_{1,n}B\\
\hdots& \ddots& \hdots\\
a_{n,1}B& \ldots& a_{n,n}B
\end{pmatrix}.
\end{align*}
The Kronecker product is associative and has the so-called mixed-product property that describes its relationship with the usual matrix product in the following way: given matrices $A,B,C,D$ such that the below operations are well-defined, we have
\begin{align*}
(A\otimes B)(C\otimes D) = (AC)\otimes (BD).
\end{align*}
Given a matrix $M$ and $k\in\mathbb{N}$, we define $M^{\otimes k}$ to be the $k$-fold Kronecker product of $M$ with itself. As a consequence of the mixed-product property, we get by an easy induction that
\begin{align}\label{eq:mixed-product}
(AB)^{\otimes k} = A^{\otimes k}B^{\otimes k}.
\end{align}

The \emph{trace} $\trace{M}$ of a matrix $M\in \mathbb R^{n\times n}$ is the sum of the main diagonal entries, i.e., $\trace{M} = \sum_{i\in [n]}M_{i,i}$. For two matrices $A\in \mathbb R^{n\times n}$ and $B\in \mathbb{R}^{m\times m}$, we always have $\trace{A\otimes B} = \trace{A} \trace{B}$ and thus also for every $k\in \mathbb{R}$, we have $\trace{A^{\otimes k}} = \trace{A}^k$.

\section{Lower Bound Overview}\label{s:mainResult}

Let $X := \setcond{x_i}{i\in[n]}$, $Y:= \setcond{y_i}{i\in[n]}$, and $Z:= \setcond{z_{i,j}}{i,j\in[n]}$. Remember from Example~\ref{ex:lineage} that
\begin{align*}
h_0^n:= \bigvee_{i,j \in [n]} (x_i \wedge y_j \wedge z_{i,j}).
\end{align*}
Our main technical result is the following.
 
\begin{theorem} \label{thm:lb_main}
	Any {\dDNNF} computing $h_0^n$ has size $2^{\Omega(n)}$.
\end{theorem}

It is now standard to prove lower bounds in knowledge compilation via a connection to communication complexity \cite{DBLP:conf/ijcai/BovaCMS16}. We need a non-standard version.

To formalise this we need the following definitions.
 Given a partition $(\Pi_0,\Pi_1)$ of a set of variables $V$, a set $R \subseteq \{0,1\}^V$ is a \emph{(combinatorial)
 $(\Pi_0,\Pi_1)$-rectangle} 
 if $R = S \times T$ where $S \subseteq \set{0,1}^{\Pi_0}$ and $T \subseteq \set{0,1}^{\Pi_1}$.
  Here $\times$ denotes the normal Cartesian product. We say that a rectangle $R$ is \emph{balanced} if both $\Pi_0$ and $\Pi_1$ have size at least $n/3$. Then a set of rectangles $\set{R_i}_{i\in[\ell]}$ is called a \emph{rectangle cover} for a Boolean function $g \colon \set{0,1}^{V} \to \set{0,1}$ if $g^{-1}(1) = \bigcup_{i \in [\ell]}R_i$. Moreover, if all the $R_i$ are disjoint, we say the cover is \emph{disjoint} and if every rectangle is balanced we say that the cover is \emph{balanced}. The standard connection to {\dDNNF} size is the following.

\begin{lemma}[\cite{DBLP:conf/ijcai/BovaCMS16}]\label{lem:standard_dDNNF_rectangle}
Let $C$ be a {\dDNNF} computing a Boolean function $g$. Then there exists a disjoint balanced rectangle cover for $g$ of size at most $|C|$. 
\end{lemma}
Lemma~\ref{lem:standard_dDNNF_rectangle} lets us show lower bounds for {\dDNNF} representations of functions by showing lower bounds for the size of any of their rectangle covers, see~\cite{DBLP:conf/ijcai/BovaCMS16} for applications.

For our variant, we only balance with respect to a subset of variables and also require a stricter version of balancedness. For sets $B, X,Y \subseteq V$ we say that an $(X,Y)$-rectangle $R$ is \emph{strongly $B$-balanced} if $4|B|/9 \le |X \cap B| , |Y \cap B| \le 5|B|/9$. A rectangle cover for a Boolean function $g \colon \set{0,1}^{V} \to \set{0,1}$ then called a strongly $B$-balanced rectangle cover for $g$ if every rectangle in the cover is strongly $B$-balanced. If $B = V$ we just say that a rectangle or cover is strongly balanced rather than strongly $B$-balanced. Our next result essentially says that, instead of using the usual balanced rectangle covers, we can also show lower bounds for {\dDNNF} by using lower bounds for \emph{strongly} balanced rectangle covers, and the relationship between the two sizes degrades only polynomially with respect to Lemma~\ref{lem:standard_dDNNF_rectangle}.

\begin{lemma} \label{lem:lb_tech_stricter_balance}
Let $C$ be a {\dDNNF} computing $g \colon \set{0,1}^V \to \set{0,1}$ and let $B \subseteq V$. Then there exists a disjoint strongly $B$-balanced rectangle cover for $v$ of size at most $|C|^4$.
\end{lemma}

We prove Lemma~\ref{lem:lb_tech_stricter_balance} in Section~\ref{s:strong_balanced_cover}. In the rest of this section we assume it and show how to lower bound the size of strongly balanced rectangle covers.

So suppose that $h_0^n$ admits a {\dDNNF} of size $2^{\epsilon n/4}$, for some constant $\epsilon >0$. Then by Lemma~\ref{lem:lb_tech_stricter_balance} there exists a disjoint strongly $(X \cup Y)$-balanced rectangle cover $\mathcal P$ for $h_0^n$ of size $2^{\epsilon n}$. Trivially, the rectangles in the cover have at most $2^{\epsilon n}$ different underlying partitions. We will use the fact that this number of partitions is relatively small to show that we can extract a hard subfunction in a specific way. To do so, we need some more definitions. Given a permutation $\pi \colon [n] \to [n]$ and a partition $P= (\Pi_0, \Pi_1)$ of $\var{h_0^n}$ the \emph{crossing number of $P$ with respect to $\pi$} is the number of $i \in [n]$ such that $x_i$ and $y_{\pi(i)}$ are on different sides of the partition $P$. We denote this by $\cross{P, \pi}$. 
We will use the following result that states that for every set $\mathcal P$ of not too many rectangles, there is a permutation $\pi$ that has a high crossing number with respect to all rectangles $P\in \mathcal P$.

\begin{lemma}\label{lem:crossing}
For every $\delta >0$ there exists an $\epsilon>0$, such that for every set~$\mathcal{P}$ of strongly $(X \cup Y)$-balanced partitions of $\var{h_0^n}$ with $|\mathcal{P}| \le 2^{\epsilon n}$, there exists a permutation $\pi \colon [n] \to [n]$ such that for all $P \in \mathcal P$ we have $\cross{P, \pi} \ge (\frac{40}{81} - \delta)n$.
\end{lemma}
We defer the proof of Lemma~\ref{lem:crossing} to Section~\ref{s:crossing}.
Note that Lemma~\ref{lem:crossing} is close to optimal in the sense that the constant $\frac{40}{81}$ cannot be improved by much: choose a single rectangle $P$ with a partition $(\Pi_0, \Pi_1)$ such that both $\Pi_0$ and $\Pi_1$ contain half of the variables in $X$ and $Y$. Then for any permutation $\pi$ we have $\cross{P, \pi} \le |X\cap \Pi_0| = \frac{n}{2}$.

By Lemma~\ref{lem:crossing}, there exists some $\epsilon >0$ such that for
 every set of strongly $(X \cup Y)$-balanced partitions~$\mathcal{P}$ of $\var{h_0^n}$ of size at most $2^{\epsilon n}$, 
there exists $\pi \in S_n$ such that $\cross{P, \pi} \ge 0.49n$ for every $P \in \mathcal{P}$.
 Towards a proof of Theorem~\ref{thm:lb_main}, suppose for a contradiction that $h_0^n$ admits a {\dDNNF} of size $2^{\epsilon n/4}$, then there exists a disjoint strongly $(X \cup Y)$-balanced rectangle cover $\mathcal{R}$ for $h_0^n$ of size $2^{\epsilon n}$.
 Let $\mathcal{P}$ be the set of partitions of rectangles in the cover and let $\pi \in S_n$ be the permutation such that $\cross{P, \pi} \ge 0.49n$ for all $P \in \mathcal{P}$. Now consider the function
\begin{align}\label{eq:hnpi}
h_{\pi}^n:= \bigvee_{i \in [n]} x_i \wedge y_{\pi(i)}.
\end{align}
This function can be obtained from $h_0^n$ by setting $z_{i,j} = 1$ if $j = \pi(i)$ and $z_{i,j} = 0$ otherwise. Then by applying this selection to each rectangle in $\mathcal{R}$ we obtain a disjoint strongly $(X \cup Y)$-balanced rectangle cover $R_{\pi}$ for $h_{\pi}$ of size at most $2^{\epsilon n}$. Moreover, since we have not touched the variables in $X \cup Y$ the crossing number of every underlying partition of a rectangle in the cover with respect to $\pi$ is still at least $0.49n$. By relabelling variables it follows that to prove Theorem~\ref{thm:lb_main} it suffices to consider the set intersection function
\begin{align*}
\Int_n(X, Y) := \bigvee_{i \in [n]} x_i \wedge y_{i}
\end{align*}
and prove the following result. For convenience, we say that a partition $P$ of $X \cup Y$ has \emph{crossing number} $\alpha$ if the crossing number of $P$ with respect to the identity permutation is~$\alpha$. Then we say that a \emph{rectangle cover has crossing number~$\alpha$} if the underlying partition of every rectangle in the cover has crossing number $\alpha$.

\begin{theorem} \label{thm:lb_int}
Every disjoint strongly balanced rectangle cover for $\Int_n$ with crossing number at least $0.49n$ has size $2^{\Omega(n)}$.
\end{theorem}

We will show Theorem~\ref{thm:lb_int} in Section~\ref{s:lb_int}. Here, we show how Theorem~\ref{thm:lb_int} together with Lemma~\ref{lem:lb_tech_stricter_balance} and Lemma~\ref{lem:crossing} implies Theorem~\ref{thm:lb_main}.

\begin{proof}[Proof of Theorem~\ref{thm:lb_main}]
 By way of contradiction, assume that Theorem~\ref{thm:lb_main} fails. Then for every $\varepsilon > 0$, there is a {\dDNNF} computing $h_0^n$ of size at most $2^{\varepsilon n/4}$. Therefore, by Lemma~\ref{lem:lb_tech_stricter_balance}, there is a strongly $(X \cup Y)$-balanced rectangle cover of $h_0^n$ of size at most $2^{\varepsilon n}$. Now choose $\delta  = \frac{1}{1000}$, then we can choose a fixed $\varepsilon^*$ such that, by Lemma~\ref{s:crossing}, for every $\varepsilon < \varepsilon^*$ the crossing number of any disjoint strongly balanced rectangle cover $\mathcal P$ of size $2^{\varepsilon n}$ of $h_0^n$ is at least $0.49n$.

Assuming Theorem~\ref{thm:lb_int}, there exists a $\gamma > 0$ such that every disjoint strongly balanced rectangle cover for $\Int_n$ with crossing number at least $0.49n$ has size at least $2^{\gamma \cdot n}$. Therefore, there also exists such a cover for $h^n_{\pi}$, by just relabelling variables. But then taking $\epsilon < \gamma$ this is a contradiction to the assumption that there is a {\dDNNF} for $h_0^n$ of size $2^{\epsilon n/4 }$.
\end{proof}

It remains to prove Lemma~\ref{lem:lb_tech_stricter_balance}, Lemma~\ref{lem:crossing} and, in particular, Theorem~\ref{thm:lb_int}, which is the main technical work of this paper. We will do so in the next section.

\section{\texorpdfstring{A Lower Bound for $\Int_n$}{A lower Bound for the Intersection Function}}\label{s:lb_int}

In this section, we will prove Theorem~\ref{thm:lb_int} with the help of the so-called \emph{discrepancy method}, see e.g.~\cite[Chapter 5]{RaoY2020}. 
To this end let $I$ be the set of all inputs to $\Int_n$, formally $I$ is the set of all assignments from $X \cup Y \to \{0,1\}$. Let $I_i$ be the projection of $I$ to $\{x_i, y_i\}$. Let $A \subseteq I$ be the set of inputs $h$ such that the number of terms of $\Int_n$ satisfied by $h$ is odd, which is equivalently the case when the number of indices $i$ such that $x_i \wedge y_i$ is true is odd. We define $B:= I \setminus A$. Note that $B$ contains assignments that do not satisfy~$\Int_n$, because in that case zero terms are satisfied.

We define a measure over the set of inputs as follows: 
First for each $i \in [n]$ we define a random variable $\RVIi$ which takes as a value an assignment to $\{x_i, y_i\}$. For $a,b\in \set{0,1}$, we write $\RVIi = (a,b)$ for the event in which $\RVIi$ is equal to the assignment $x_i \mapsto a$ and $y_i \mapsto b$. Then $\RVIi$ is defined to have the following distribution.
\[
\prob{\RVI_i = (a,b)} = \begin{cases}
1/10 & a= b =1\\
3/10 & \textrm{otherwise.}
\end{cases}
\]
Then let $\RVI$ be a random variable which takes values in $I$ and has as its distribution the product distribution of all the $\RVIi$, for $i \in [n]$. The idea is that we set each of the pairs $\set{x_i, y_i}$ independently, but correlate the assignment of $x_i$ with that of $y_i$. We define a measure $\mu \colon 2^{I} \to [0,1]$ by $\mu(U) = \prob{\RVI \in U}$.

Now to prove Theorem~\ref{thm:lb_int} it suffices to prove the following two lemmas.

\begin{lemma} \label{lem:rect_disc}
Let $r \in[n]$ and let $R$ be a $(\Pi_0,\Pi_1)$-rectangle where $(\Pi_0, \Pi_1)$ has crossing number $r$. Then $|\mu(R \cap A) - \mu(R \cap B)|	\le (0.8)^r$. 
\end{lemma}
The quantity $|\mu(R \cap A) - \mu(R \cap B)|$ is a way of writing the so-called \emph{discrepancy} of the function that computes the parity of the satisfied terms of $\Int_n$. We remark that discrepancy arguments have a long history in communication complexity, see~\cite{KushilevitzN97, RaoY2020} for textbook introductions. We adapt this line of work to our setting here. Conceptually, this is similar to a lower bound proved by Sauerhoff~\cite{Sauerhoff03}, which implies the only previously known succinctness separation between {\DNNF} and {\dDNNF} \cite{DBLP:conf/ijcai/BovaCMS16}. However, the details of the approach are quite different.

The proof of Lemma~\ref{lem:rect_disc} is rather technical and long, so we defer it to the end of this section. The next lemma lower bounds the difference in the weight of the $A$-inputs and the weight of the $B$-inputs in $\Int_n^{-1}(1)$.

\begin{lemma} \label{lem:total_disc}
For sufficiently large $n\in \mathbb N$, we have
\begin{align*}|\mu(A \cap \Int_n^{-1}(1)) - \mu(B \cap \Int_n^{-1}(1))| \ge (0.899)^n\end{align*}
\end{lemma}
\begin{proof}
The idea is that by the definition of the distribution $\RVI$ we have $\mu(\Int_n^{-1}(0)) = (0.9)^n$ and we can use Lemma~\ref{lem:rect_disc}. 

In detail, $I$ is a rectangle with respect to any partition and so in particular it is a rectangle with respect to the partition $(X,Y)$ which has crossing number $n$. Therefore, by Lemma~\ref{lem:rect_disc} we have $|\mu(A) - \mu(B)| \le (0.8)^n$. Moreover, by definition $A \cap \Int_n^{-1}(1) =A$ and so $\Int_n^{-1}(0) \subseteq B$. Therefore,
\begin{align*}
	|\mu(A \cap \Int_n^{-1}(1)) - \mu(B \cap \Int_n^{-1}(1))| &= |\mu(A) - \mu(B \cap \Int_n^{-1}(1))| \\
	&= |\mu(A) - [\mu(B) - \mu(B \cap \Int_n^{-1}(0))]| \\
	&= |[\mu(A) - \mu(B)] + \mu(\Int_n^{-1}(0))| \\
	&\ge 0.9^n - (0.8)^n > (0.899)^n
\end{align*}
where the last inequality holds whenever $n$ is sufficiently large.
\end{proof}

Before proving Lemma~\ref{lem:rect_disc} we show how the two previous lemmas imply Theorem~\ref{thm:lb_int}.

\begin{proof}[Proof of Theorem~\ref{thm:lb_int}]
Let $\{R_i\}_{i \in [\ell]}$ be a disjoint strongly balanced rectangle cover for $\Int_n$ with crossing number at least $0.49n$. Since the underlying partition of every $R_i$ has crossing number at least $0.49n$ we have by Lemma~\ref{lem:rect_disc} that $|\mu(R_i \cap A) - \mu(R_i \cap B)| \le (0.8)^{0.49\cdot n} \le (0.897)^n$. Since all the $R_i$ are disjoint and we obtain with Lemma~\ref{lem:total_disc} 
\begin{align*}
(0.899)^n &\le |\mu(A \cap \Int_n^{-1}(1)) - \mu(B \cap \Int_n^{-1}(1))| \\
&= |\sum_{i \in [\ell] } \mu(R_i \cap A) - \mu(R_i \cap B) | \\
&\le \ell \cdot (0.897)^n
\end{align*}
which implies that $\ell = 2^{\Omega(n)}$. 
\end{proof}

All that remains is to prove Lemma~\ref{lem:rect_disc}. To this end, we first simplify by considering only some of the variables of $X\cup Y$.
Fix $r\in [n]$ and let $I_r$ be the assignments to the variables $V_r:=\{x_i, y_i\mid i\in [r]\}$ and let $\RVI_r$ be the random variable that has the same distribution on $V_r$ as $\RVI$. Let $\mu_r$ be the corresponding measure defined analogously to $\mu$.
Consider the function 
\[
\Int_r := \bigvee_{i \in [r]} x_i \wedge y_i,
\]
We define $A_r$ and $B_r$ analogously to $A$ and $B$ but with respect to $\Int_r$.

\begin{lemma}\label{lem:onlySplit}
For every rectangle $R$ of $\Int_n$ with the partition $(\Pi_0, \Pi_1)$, there is a rectangle $R'$ for $\Int_r$ with the partition $(\Pi_0 \cap V_r, \Pi_1 \cap V_r)$ such that
\begin{align*}
|\mu(R\cap A) - \mu(R\cap B)| \le |\mu_r(R'\cap A_j) - \mu_r(R'\cap B_j)|.
\end{align*}
\end{lemma}
\begin{proof}
Let $V_r^-:= (X\cup Y)\setminus V_r$, i.e.~$V_r^-$ contains exactly the variables of $\Int_n$ not in $V_r$. Let $I_r^-$ be the set of assignments to $V_r^-$. Furthermore, let $\RVI_r^-$ be the random variable on $I_r^-$ distributed as $\RVI$.
We define the function $\operatorname{sign} \colon \Int_r\to \set{-1, 1}$ by setting for every input $j \in I_r^-$ the value $\sign{j} = 1$ if the number of terms in $\Int_n$ satisfied by $j$ is odd and $\sign{i} = -1$ if this number is even.
Finally, for $j \in I_r^-$ we let $R_j$ consist of all $i\in I_r$ such that the combination $i\cup j$ is in $R$. Note that $R_j$ is always a rectangle respecting $\Int_r$ with partition $(\Pi_0\cap V_r, \Pi_1\cap V_r)$.
Then observing that for every $j \in I_r^-$ and every $i\in R_j$ we have $\mu(i\cup j) = \mu_r(i) \cdot \mu_r^{-}(j)$, because $\RVI$ is a product distribution, we obtain that
\begin{align*}
	|\mu(R \cap A) - \mu(R \cap B)| 
	&= \left|\sum_{j \in J} \sign{j} \cdot \mu_r^{-}(j) 
	\left[\mu_r(R_j \cap A_j) - \mu_r(R_j \cap B_j)  \right] \right| 
	 \\
	 &\le \sum_{j \in J} \left| \sign{j} \cdot \mu_r^{-}(j)  \cdot 
	 \left[\mu_r(R_j \cap A_j) - \mu_r(R_j \cap B_j) \right] \right| 
	 \\
	 &\le    \sum_{j \in J} \left| \mu_r^{-}(j)  \cdot 
	 \left[\mu_r(R_j \cap A_j) - \mu_r(R_j \cap B_j) \right] \right| 
	 \\
	 &\le \left[\sum_{j\in J} \mu_r^{-}(j) \right] \cdot \max_{j \in J} |\mu_r(R_j \cap A_j) - \mu_r(R_j \cap B_j)|
	 \\
	 &\le \max_{j \in J} |\mu_r(R_j \cap A_j) - \mu_r(R_j \cap B_j)|
\end{align*}
The first inequality follows by the triangle inequality. The second inequality holds because $\sign{j} \in \{-1,1\}$. The final inequality holds because $\sum_{j \in J}  \mu_r^{-}(j)\le 1$ since $\mu_r^-$ is a probability measure. Setting $R'$ to be the rectangle $R_j$ that maximizes the above bound, completes the proof.
\end{proof}
We are now ready to prove Lemma~\ref{lem:rect_disc}
\begin{proof}[Proof of Lemma~\ref{lem:rect_disc}]
We have that there are $r$ values $i\in [n]$ such that $x_i$ and $y_i$ are on opposite sides of the partition. By renaming variables, we may w.l.o.g.~assume that those values are exactly those in $[r]$. Then, by Lemma~\ref{lem:onlySplit} it suffices to look at $\Int_r$ with respect to a partition where $x_i$ and $y_i$ are always on different sides of the partition. We will show that for any rectangle $R_r$ with respect to such a partition we have
\[
|\mu_r(R_r \cap A_r) - \mu_r(R_r \cap B_r)| \le (0.8)^r.
\]
This will complete the proof.

Abusing notation we let the partition be $(\Pi_0, \Pi_1)$. A key idea is to define the matrix $M$ whose rows are indexed by assignments to $\Pi_0$ and whose columns are indexed by assignments to $\Pi_1$. Then each entry corresponds to an assignment to $i \in I_r$, and we let this entry of $M$ be $\sign{i} \mu_r(i)$. Since $R_j$ is a rectangle we have $R_j = S \times T$ for some $S \subseteq 2^{\Pi_0}$ and $T \subseteq 2^{\Pi_1}$. Let $\mathbf{1}_S$ be the column vector whose positions are indexed by assignments to $i \in 2^{\Pi_0}$ with a $1$ in position $i$ if $i \in S$ and a $0$ otherwise, that is $\mathbf{1}_S$ is the indicator vector for $S$. Similarly, let $\mathbf{1}_T$ be the indicator vector for $T$. Then the key observation is that
\begin{align*}
\mu_r(R_r \cap A_r) - \mu_r(R_r \cap B_r) = \sum_{i_1\in S, i_2\in T}M[i_1, i_2]| = \ind{S}^{\top} M \ind{T},
\end{align*}
where $M[i_1, i_2]$ denotes the entry of $M$ at row $i_1$ and column $i_2$.
Since $\ind{S}$ and $\ind{T}$ are $\{0,1\}$ valued vectors of length $2^{r}$ it follows that 
\[
|\mu_r(R_r \cap A_r) - \mu_r(R_r \cap B_r)| = |\ind{S}^{\top} M \ind{T}| \le \max_{\vect{s}, \vect{t} \in \set{0,1}^{2^r}} |\tvect{s} M \vect{t}|.
\] 
This quantity is called the \emph{cut norm} of the matrix $M$ which we denote by $\cutnorm{M}$ and which has played an important role in communication complexity before, see e.g.~\cite{DBLP:conf/coco/LeeSS08,DBLP:journals/mp/SudakovT25,DBLP:journals/siamcomp/AlonN06,DBLP:journals/toc/HosseiniHL22}. We want to bound this norm. The key thing to notice is that, since $\mu_r$ is a product distribution, $M$ can be written as a tensor power of a $2\times 2$ matrix. That is, let 
\[ N:= 
\begin{pmatrix}
0.3 & 0.3 \\
0.3 & -0.1
\end{pmatrix}.
\]
Then by appropriately ordering the rows and columns $M = N$ if $r=1$. More generally an easy induction proves that 
\[
M = N^{\otimes r}:= \underbrace{N \otimes N \otimes \cdots \otimes N}_{r\text{ times}},
\] where $\otimes$ is the \emph{Kronecker product}, see the preliminaries.
To summarise, we have shown so far that
\begin{align}\label{eq:clmsummary}
|\mu_r(R_r\cap A_r)- \mu_r(R_r\cap B_r)| \le \cutnorm{N^{\otimes r}}.
\end{align}
Thus, if we can bound $\cutnorm{N^{\otimes r}}$, we are done.

 A simple brute force calculation shows that $\cutnorm{N} = 0.8$ (we just check all $16$ possible vector pairs). Unfortunately, the cut norm does not tensorise in general, that is there are matrices $C$ such that $\cutnorm{C \otimes C} \ne \cutnorm{C}^2$. For example, if 
 \[
  C = \begin{pmatrix}
0.25 & 0.25 \\
0.25 & -0.25
\end{pmatrix}.
\]
then $\cutnorm{C \otimes C} =5/16$ but  $\cutnorm{C} = 1/4$.
However, for us tensorisation would be desirable as it would enable us to immediately conclude that $\cutnorm{M} = \cutnorm{N}^r = (0.8)^r$, which would complete the proof.
Fortunately, we are lucky in the sense that for our specific matrix $M$ the cut norm tensorises. In fact we only need the following upper bound.

\begin{claim}\label{clm:fred}
For every $k \ge 1$, $\cutnorm{N^{\otimes k}} \le (0.8)^k$.
\end{claim}

\begin{claimproof}
To prove this, the idea is that we will we decompose $M$ using an orthogonal matrix as its core.
Concretely, set 
\begin{align*}
 D=\begin{pmatrix}0.3&0\\0&0.1\end{pmatrix},\qquad
 K=\begin{pmatrix}\frac12&\frac{\sqrt3}{2}\\[3pt]\frac{\sqrt3}{2}&-\frac12\end{pmatrix}.
\end{align*}
Then we claim that $K$ is orthonormal and $N=2D^{1/2}KD^{1/2}$.
Indeed, the columns of $K$ are unit vectors ($\frac14+\frac34=1$) and orthogonal ($\frac12\cdot\frac{\sqrt3}{2}+\frac{\sqrt3}{2}\cdot(-\frac12)=0$), so $K^\top K=I$. With $D^{1/2}=\operatorname{diag}(\sqrt{0.3},\sqrt{0.1})$, the $(i,j)$ entry of $2D^{1/2}KD^{1/2}$ equals $2\sqrt{D_{ii}}K_{ij}\sqrt{D_{jj}}$, that is,
\begin{align*}
 2\sqrt{0.3}\cdot\tfrac12\cdot\sqrt{0.3}=0.3,\qquad
 2\sqrt{0.3}\cdot\tfrac{\sqrt3}{2}\cdot\sqrt{0.1}=\sqrt3\sqrt{0.03}=0.3
\end{align*}
in positions $(1,1)$ and $(1,2)=(2,1)$, and $2\sqrt{0.1}\cdot(-\frac12)\cdot\sqrt{0.1}=-0.1$ in position $(2,2)$. So indeed $K$ is orthonormal and $N=2D^{1/2}KD^{1/2}$.

From Equation~(\ref{eq:mixed-product}) in the Preliminaries, we get that
\begin{align*}
 N^{\otimes k}=2^k E^{1/2}UE^{1/2},\qquad E:=D^{\otimes k},\quad U:=K^{\otimes k},
\end{align*}
where $E$ is diagonal with non-negative entries (and $E^{1/2}=(D^{1/2})^{\otimes k}$), and $U$ is orthogonal, being a tensor product of orthogonal matrices.

Let $x,y\in\{0,1\}^{2^k}$ and put $u=E^{1/2}x$, $v=E^{1/2}y$. By Cauchy--Schwarz and as orthogonal matrices preserve the Euclidean norm
\begin{align*}
 |x^\top N^{\otimes k}y| = |2^k u^\top Uv |\leq 2^k\|u\|_2\|Uv\|_2=2^k\|u\|_2\|v\|_2.
\end{align*}
Since $x_i\in\{0,1\}$, we have $\|u\|_2^2=\sum_i E_{ii}x_i^2\leq\sum_i E_{ii}=\operatorname{tr}(E)$, and likewise for $v$. Finally $\operatorname{tr}(E)=\operatorname{tr}(D^{\otimes k})=(\operatorname{tr}(D))^k=(0.3+0.1)^k= (0.4)^k$, so
\begin{align*}
 |x^\top N^{\otimes k}y|\leq 2^k\operatorname{tr}(E)=2^k(0.4)^k=(0.8)^k,
\end{align*}
which proves the claim.
\end{claimproof}
Combining (\ref{eq:clmsummary}) and Claim~\ref{clm:fred} completes the proof of the lemma.
\end{proof}

\section{Strongly Balanced Covers and {\dDNNF}} \label{s:strong_balanced_cover}
Recall that for sets $B, X,Y \subseteq V$ we say that an $(X,Y)$-rectangle $R$ is \emph{strongly $B$-balanced} if $4|B|/9 \le |B \cap X|, |B \cap Y| \le 5|B|/9$. A disjoint \emph{strongly $B$-balanced}  rectangle cover for a Boolean function $g \colon \set{0,1}^{V} \to \set{0,1}$, is a disjoint rectangle cover for $g$ such that every rectangle is strongly $B$-balanced. It will be convenient to assume that we are working with a \emph{smooth} {\dDNNF} $C$: this means that for every $\vee$-gate $g$ of $C$ we have $\var{c_1} = \var{c_2}$ for all children $c_1, c_2$ of $g$. It is well-known that for all {\dDNNF}~$C$ there is an equivalent smooth {\dDNNF} $C'$ with $|C'| \le |C|^2$~\cite{DarwicheM02}. Therefore, to prove Lemma~\ref{lem:standard_dDNNF_rectangle} it suffices to prove the following.

\begin{lemma} \label{lem:lb_tech_stricter_balance_smooth}
Let $C$ be a smooth {\dDNNF} computing $g \colon \set{0,1}^V \to \set{0,1}$ and let $B \subseteq V$ with $B$ sufficiently big. Then there exists a disjoint strongly $B$-balanced rectangle cover for $g$ of size at most $|C|^2$. 
\end{lemma}

For the purposes of this proof it is helpful to think of $C$ as computing a set of assignments to $V$. Formally, if $C$ computes $g \colon \set{0,1}^V \to \set{0,1}$ then we write $S(C) := g^{-1}(1)$. Then each element of $S(C)$ is an assignment $\alpha \colon V \to \set{0,1}$. 
To prove Lemma~\ref{lem:lb_tech_stricter_balance_smooth} we need the machinery used in \cite{DBLP:conf/ijcai/BovaCMS16} to prove Lemma~\ref{lem:standard_dDNNF_rectangle}. Firstly, a \emph{certificate} of a {\DNNF} $C$ is a {\DNNF} $T$ such that $T$ contains the output gate of $C$, if $T$ contains an $\wedge$-gate $g$ of $C$ then $T$ also contains both inputs to $g$ in $C$, and if $T$ contains an $\vee$-gate $g$ of $C$ then $T$ contains exactly one input to $g$ in $C$. Each gate of $T$ inherits its labels and wires from $C$. Intuitively, each certificate is a computation in $C$. Note that the graph underlying $T$ is a binary tree, by decomposability. Moreover, by smoothness it is easy to verify that $\var{T_g} = \var{C_g}$ for each gate $g$ of~$T$.

Let $\cert{C}$ be the set of certificates of $C$. Then clearly $S(C) = \bigcup_{T \in \cert{C}} S(T)$. Moreover, let $\cert{C,g}$ be the set of certificates of $C$ containing the gate $g$. Then we define $S(C,g) = \bigcup_{T \in \cert{C,g}} S(T)$. The crucial observation leading to the proof of Lemma~\ref{lem:standard_dDNNF_rectangle} is that $S(C,g)$ is always a rectangle.

\begin{lemma}[{\cite[Theorem 1]{DBLP:conf/ijcai/BovaCMS16}}] \label{lem:cert-of-g-rectangle}
Let $C$ be a {\DNNF} on variables $V$ and let $g$ be a gate of $C$. Then $S(C,g)$ is a rectangle over $V$ with underlying partition $(\var{C_g}, V \setminus \var{C_g})$. 	
\end{lemma}

With this lemma in hand, one can prove Lemma~\ref{lem:standard_dDNNF_rectangle}, by repeatedly eliminating gates from $C$, taking the corresponding rectangles to form a cover, and showing that if $C$ is deterministic, then these rectangles are disjoint. We obtain our result by also looking at the set of certificates containing a particular \emph{pair} of gates. 

Formally, for two gates $g,h$ of a {\DNNF} $C$, let $\cert{C,g,h}$ be the set of certificates of $C$ containing the gates $g$ and $h$ and let $S(C,g,h) = \bigcup_{T \in \cert{C,g,h}} S(T)$, i.e. the union of the satisfying assignments of all certificates containing $g$ and $h$. We say that $g$ is a \emph{ancestor} of $h$ if there is a directed path in $C$ (viewed as a DAG) from $h$ to $g$ (so $h$ is a gate of $C_g$). If $g$ is an ancestor of $h$ we say that $h$ is a \emph{descendant} of $g$. If $g$ is neither an ancestor nor a descendant of $h$ we say that $g$ and $h$ are \emph{incomparable}. We will show that $S(g,h)$ is a rectangle, whose underlying partition depends on how $g$ and $h$ are related. For technical reasons, we first give a descent argument which allows us to tighten the balancedness window compared to prior work. Recall that we also only balance with respect to a subset $B \subseteq V$. For a gate $g$ of a {\DNNF} $C$ we write $\varb{g}:= \var{g} \cap B$. We similarly write $\varb{C}:= \var{C} \cap B$. 

\begin{lemma} \label{lem:stricter_descent}
	Let $T$ be a certificate of a smooth {\DNNF} $C$ over a variable set $V$ and let $B \subseteq V$ with $|B| =n$ sufficiently big. Suppose that $|\varb{C}| > 4n/9$. Then there exists a pair of gates $g,h$ of $T$ such that one of the following holds 
	\begin{enumerate}
		\item $|\varb{g}| \in [4n/9,5n/9]$, or
		\item $g$ is an ancestor of $h$ and $|\varb{g} \setminus \varb{h}| \in [4n/9,5n/9]$, or
		\item $g$ and $h$ are incomparable and $|\varb{g} \cup \varb{h}| \in [4n/9,5n/9]$.
	\end{enumerate}
\end{lemma}

\begin{proof}
	First, for each $\wedge$-gate $g$ of $C$ we fix a child $c$ of $g$ with $|\varb{c}| \ge |\varb{g}|/2$. We call this~$c$ the \emph{heavy child of $g$}. Note that a heavy child always exists since $g$ has fan-in two. A key idea in the proof is to search for gates along a path consisting of heavy children. Formally, given a certificate $T$ of~$C$ a \emph{heavy descent} in $T$ starts from some specified gate, moves to the heavy child at each $\wedge$-gate, and to the unique child at each $\vee$-gate.

	We first find a $\wedge$-gate $g$ of $T$ with $|\varb{g}| \in [n/3, 2n/3]$. This can be done by heavy descent from the output gate, which terminates when we first find a gate $g$ with $|\varb{g}| \le 2n/3$ for the first time (see \cite[Theorem 6]{DBLP:conf/ijcai/BovaCMS16}). If the descent stops immediately at the output gate $s$, we have the required gate since $|\varb{s}| = |\varb{C}| > 4n/9 > n/3$. Otherwise, since at each stage in our descent the number of variables in $B$ below the current gate at most halves we also have $|\varb{g}| \ge n/3$ as required.
	If $|\varb{g}| \in [4n/9,5n/9]$ we are done. Otherwise, we make a case distinction based on whether $|\varb{g}| \in [n/3, 4n/9]$ or $|\varb{g}| \in [5n/9,2n/3]$.

	So first suppose that $|\varb{g}| \in [5n/9,2n/3]$. Then we aim to find a descendant $h$ of $g$ such that $|\varb{h}| \in [|\varb{g}|-5n/9, |\varb{g}|-4n/9]$. 
	If we can find such a $h$ we are in Case~(2) from the lemma statement, as $|\varb{g} \setminus \varb{h}| = |\varb{g}| - |\varb{h}|$, since $h$ is a descendant of $g$.
To find such a gate we perform a heavy descent starting from $g$, until we reach a gate $h$ with $|\varb{h}| \le |\varb{g}|-4n/9$. We always find a gate since $|\varb{g}| > 4n/9$ and as at each input gate $i$ we have $|\varb{i}| \le 1 \le |\varb{g}|-4n/9$. It remains to show that $|\varb{h}| \ge |\varb{g}| -5n/9$.

	Towards this, let $p$ be the unique parent of $h$ in $T$. Then we also visited $p$ in our descent which implies that $|\varb{p}| > |\varb{g}|-4n/9$ and that $h$ is the heavy child of $p$. Therefore,  
$|\varb{h}| \ge |\varb{p}|/2 > |\varb{g}|/2 - 2n/9.$
It follows that 
	\begin{align*}
		|\varb{g}| - |\varb{h}| &\le  |\varb{g}| - (|\varb{g}|/2 - 2n/9) \\
		 &\le |\varb{g}|/2 + 2n/9 \\
		 &\le n/3  + 2n/9 = 5n/9
	\end{align*}
	where in the final inequality we use that $|\varb{g}| \le 2n/3$. This completes the case where $|\varb{g}| \in [5n/9, 2n/3]$.

	It remains to consider the case where $|\varb{g}| \in [n/3, 4n/9]$. Since $\varb{C} > 4n/9$ it follows that $g$ is not the output gate of $C$.  Therefore, we can let $p$ be the unique parent of $g$ in $T$.  Then $p$ is a $\wedge$-gate, since $\var{g} \neq \var{p}$, which would contradict smoothness if $g$ were a $\vee$-gate. Therefore, let $\hat{g}$ be the other child of $p$ (which is also a gate of $T$ by the definition of a certificate). Then by decomposability every gate in $T_{\hat{g}}$ is incomparable with $g$. So it suffices to find a gate $h$ in $T_{\hat{g}}$ with $|\varb{h}| \in [4n/9 - |\varb{g}|, 5n/9 - |\varb{g}|]$. Similarly to in the previous case we find such a gate by a descent in the subcircuit $T_{\hat{g}}$.

	In detail, we start at $\hat{g}$ and again always move to heavy children. We terminate our descent when we find a gate $h$ with $|\varb{h}| \le 5n/9 -|\varb{g}|$. Let $\hat{p}$ be the parent of $h$. Then since $h$ is a heavy child of $\hat{p}$ we have $|\varb{h}| \ge |\varb{\hat{p}}|/2$ and so since our descent did not terminate at $\hat{p}$ we have $|\varb{h}| \ge 5n/18 - |\varb{g}|/2$. Therefore,
	\begin{align*}
		|\varb{g}| + |\varb{h}| &\ge |\varb{g}| + (5n/18 -  |\varb{g}|/2) \\
		 &\ge |\varb{g}|/2 + 5n/18 \\
		 &\ge n/6  + 5n/18 = 4n/9,
	\end{align*}
where in the penultimate inequality we use that $|\varb{g}| \ge n/3$. The result follows.
\end{proof}

We next show that $S(C,g,h)$ is a rectangle with an appropriate partition (depending on the relation between $g$ and $h$). In fact, we need a slightly more general statement, which is needed to ensure that the final rectangle cover we obtain is disjoint. Towards this, observe that the proof of Lemma~\ref{lem:stricter_descent} associates with each certificate $T$ of $C$ a pair of gates $g(T),h(T)$ witnessing the lemma in a canonical way. In detail, following the proof, for a certificate $T$ of $C$, we first perform a heavy descent from the output gate until we reach a gate $g$ with $\varb{g} \in [n/3,2n/3]$. Then:
\begin{itemize}
	\item if $\varb{g} \in [4n/9,5n/9]$, we set $g(T) = h(T) = g$.
	\item If instead $\varb{g} \in [5n/9,2n/3]$, we perform a second heavy descent starting from $g$, until we reach a $h$ with  $|\varb{h}| \in [|\varb{g}|-5n/9, |\varb{g}|-4n/9]$. We set $g(T) = g$ and $h(T) = h$.
	\item Otherwise, $\varb{g} \in [n/3,4n/9]$. Then we perform a second heavy descent starting from $p$, the unique parent of $g$ in $T$, until we reach a $h$ such that $|\varb{h}| \in [4n/9 - |\varb{g}|, 5n/9 - |\varb{g}|]$. Then we set $g = g(T)$ and $h = h(T)$.
\end{itemize}

The key idea is that instead of considering all of  $\cert{C,g,h}$, we consider 
\[
 \certb{C,g,h} := \setcond{T \in \cert{C,g,h}}{g = g(T), h = h(T)}.
\] 
That is only those certificates in $\cert{C,g,h}$ where $(g,h)$ is the canonical witness to Lemma~\ref{lem:stricter_descent}. Then we show that $S^b(C,g,h):= \bigcup_{T \in \certb{C,g,h}} S(T)$ is a strongly $B$-balanced rectangle.

\begin{lemma} \label{lem:certifiate_rectangles}
For two gates $g,h$ of a smooth {\DNNF} $C$ over variables $V$ we have: 
\begin{enumerate}
	\item If $g =h$, then $S^b(C,g,h)$ is a $(\var{g}, V \setminus \var{g})$-rectangle.
	\item If $g$ is an ancestor of $h$ then $S^b(C,g,h)$ is a $(\var{g} \setminus \var{h}, \var{h} \cup (V \setminus \var{g}))$-rectangle.
	\item If $g$ and $h$ are incomparable then $S^b(C,g,h)$ is a $(\var{h} \cup \var{g}, V \setminus (\var{h} \cup \var{g}))$-rectangle.
\end{enumerate}
\end{lemma}
\begin{proofsketch}
The basic idea is similar to that of the proof of Lemma~\ref{lem:cert-of-g-rectangle} in~\cite{DBLP:conf/ijcai/BovaCMS16}: we show that, given two certificates $T, T'$ in some $S^b(C,g,h)$, we can swap subtrees of the certificates that are rooted in $g$ and $h$ to construct new certificates in the same $S^b(C,g,h)$. It follows then that the certificates in $S^b(C,g,h)$ form a rectangle with the desired partition. We give the details in Appendix~\ref{app:rectangle}.
\end{proofsketch}
\begin{toappendix}
\section{Proof of Lemma~\ref{lem:certifiate_rectangles}}\label{app:rectangle}
\end{toappendix}
\begin{appendixproof}
Since $C$ is fixed in this proof we just write $S^b(g,h)$ and $\certb{g,h}$ instead of $S^b(C,g,h)$ and $\certb{C,g,h}$ respectively.
Suppose that $\alpha, \beta \in S^b(g,h)$. Then there exist certificates $T, \hat{T} \in \certb{g,h}$ such that $\alpha \in S(T)$ and $\beta \in S(\hat{T})$. Moreover, $T$ and $\hat{T}$ are trees.

For (1) suppose $g=h$. Let $\alpha'$ be the restriction of $\alpha$ to $X:= \var{g}$ and $\beta'$ be the restriction of $\beta$ to $Y:= V \setminus \var{g}$. It suffices to show that $\gamma:= \alpha' \times \beta' \in S^b(g,g)$,  i.e. that we can construct some certificate $U \in \certb{g,h}$ with $\gamma \in S(U)$. We form $U$ from $\hat{T}$ by replacing the subcircuit $\hat{T}_g$ with $T_g$. Clearly, $U \in \cert{g,g}$ and $\gamma \in S(U)$, by decomposability. Moreover, note that the heavy descent in $\hat{T}$ terminates at $g$. Therefore, it is unaffected by the fact we replaced $\hat{T}_g$ to form $U$. So the heavy descent in $U$ also terminates at $g$. So $U \in \certb{g,g}$, as required.

We prove (2) and (3) similarly. For (2) suppose, that $g$ is an ancestor of $h$. This time let $\alpha'$ be the restriction of $\alpha$ to  $X:= \var{g} \setminus \var{h}$ and $\beta'$ be the restriction of $\beta$ to $Y:=\var{h} \cup (V \setminus \var{g})$. Then it suffices to show that $\gamma:= \alpha' \times \beta' \in S^b(g,h)$, i.e. that we can construct some certificate $U \in \certb{g,h}$ with $\gamma \in S(U)$. Again the idea is to combine $T$ and $\hat{T}$ in the right way to produce $U$. 
Formally, we start with $\hat{T}$ and first form $\hat{U}$ by replacing $\hat{T}_g$ with $T_g$. Then we form $U$ from $\hat{U}$ by replacing $\hat{U}_h$ with $\hat{T}_h$. This is well defined since $g,h$ occur in $T$ and $\hat{T}$ and as $h$ is a descendant of $g$ in both certificates. Moreover, by construction $U \in \cert{g,h}$ and it is easy to verify that $\gamma \in S(U)$. Finally, consider a heavy descent in $U$. Then this is the same as a heavy descent in $\hat{T}$ until we reach $g$. But the heavy descent in $\hat{T}$ terminates at $g$, therefore so does the heavy descent in $U$. Similarly, the heavy descent starting at $g$ in $U$ is the same as the heavy descent starting at $g$ in $T$. Therefore, both descents terminate at $h$ and so $U \in \certb{g,h}$, as required.

Finally, for (3) suppose that $g$ and $h$ are incomparable. The set up is the same as before. Let $\alpha'$ be the restriction of $\alpha$ to  $X:= \var{g} \cup \var{h}$ and $\beta'$ to be the restriction of $\beta$ to $Y:=V \setminus X$. It is enough to show that $\gamma:= \alpha' \times \beta' \in S^b(g,h)$.
This time we start with $\hat{T}$ and replace $\hat{T}_g$ with $T_g$ and $\hat{T}_h$ with $T_h$.  Both steps are well-defined since $g,h$ are gates of $T$ and $\hat{T}$. Note that $\hat{T}_h$ and $\hat{T}_g$ are disjoint since $g$ and $h$ are incomparable and $\hat{T}$ is a tree. Moreover, by construction $U \in \cert{g,h}$ and $\gamma \in S(U)$. This completes the proof of (3).
\end{appendixproof}

Finally, we prove Lemma~\ref{lem:lb_tech_stricter_balance_smooth}, which, as discussed above, implies Lemma~\ref{lem:lb_tech_stricter_balance}.

\begin{proof}[Proof of Lemma~\ref{lem:lb_tech_stricter_balance_smooth}]
	Let $n:= |B|$. First assume that $|\varb{C}| > 4n/9$. We claim that the set $\setcond{S^b(C,g(T),h(T))}{T \in \cert{C}}$ is a disjoint strongly $B$-balanced rectangle cover for $g$. First note that for every certificate $T$ of $C$ we have $T \in \certb{C,g(T),h(T)}$ which implies that 
\[
S(C) = \bigcup_{T \in \cert{C}}  S^b(C,g(T),h(T)).
\]
Secondly, by Lemmas~\ref{lem:stricter_descent} and \ref{lem:certifiate_rectangles} every $S^b(C,g(T),h(T))$ is a strongly $B$-balanced rectangle. It remains to show that the cover is disjoint. For this suppose that $S^b(C,g,h) \cap S^b(C,g',h')$ contains some assignment $\alpha$. Then there exist certificates $T,T'$ such that $\alpha \in S(T) \cap S(T')$ and such that $g(T) = g, h(T) =h, g(T') = g'$, and $h(T') = h'$. 
But since $C$ is deterministic, it is easy to see that every assignment is output by at most one certificate. Therefore, $T =T'$ and so $g=g'$ and $h=h'$. Therefore, the cover is disjoint. Finally, since there are at most $|C|^2$ possible pairs of gates of $C$ the cover has size at most $|C|^2$, which completes the proof in this case. 

 It remains to deal with the easy special case where $|\varb{C}| \le 4n/9$. Then we let $X \subseteq V$ be obtained from $\var{C}$ by adding arbitrary variables from $B \setminus \var{C}$, until we satisfy $|X \cap B| \in [4n/9,5n/9]$. Since $n$ is sufficiently large such a set must exist. Moreover, since $\var{C} \subseteq X$, whether an assignment is satisfying depends only on its values on $X$. Hence $S(C)$ is  a $(X, V \setminus X)$-rectangle. Therefore, in this case we have a strongly $B$-balanced disjoint cover of size one.
\end{proof}

Note that the only part of the proof of Lemma~\ref{lem:lb_tech_stricter_balance} that relied on determinism is the argument that the rectangle cover is disjoint. As such we get the following corollary to the above proof, which we do not use in this work but may be of independent interest.

\begin{corollary}
	Let $C$ be a {\DNNF} computing $g \colon \set{0,1}^V \to \set{0,1}$ and let $B \subseteq V$. Then there exists a strongly $B$-balanced rectangle cover for $g$ of size at most $|C|^4$. 
\end{corollary}

\section{Proof of Lemma~\ref{lem:crossing}}\label{s:crossing}

We now prove the final missing ingredient in our proof of Theorem~\ref{thm:lb_main}. Recall that, given a permutation $\pi \in S_n$ and a partition $P= (\Pi_0, \Pi_1)$ of $\var{h_0^n}$, we write $\cross{P, \pi}$ to denote the number of $i \in [n]$ such that $x_i$ and $y_{\pi(i)}$ are on different sides of the partition $P$.

\begin{lemma}[Lemma~\ref{lem:crossing} restated]
For every $\delta >0$ there exists an $\epsilon>0$, such that for every set~$\mathcal{P}$ of strongly $(X \cup Y)$-balanced partitions of $\var{h_0^n}$ with $|\mathcal{P}| \le 2^{\epsilon n}$, there exists a permutation $\pi \colon [n] \to [n]$ such that for all $P \in \mathcal P$ we have $\cross{P, \pi} \ge (\frac{40}{81} - \delta)n$.
\end{lemma}
\begin{proof}
Let $\delta >0$ and let $\mathcal{P}$ be a set of strongly $(X \cup Y)$-balanced partitions of $\var{h_0^n}$ with $|\mathcal{P}| \le 2^{\epsilon n}$, for some $\epsilon$ depending on $\delta$ which we will set later. Let $P = (\Pi_0, \Pi_1) \in \mathcal{P}$ and let $\pi$ be chosen uniformly at random from $S_n$. We show that
\begin{align}\label{eq:concentration}
\prob{\cross{P, \pi} \le \left(\frac{40}{81}  - \delta\right)} \le 2 \cdot e^{-\frac{\delta^2n}{2}}.
\end{align}

We first show how \eqref{eq:concentration} implies the lemma. So let $C$ be the event that $\cross{P, \pi} \le (\frac{40}{81}  - \delta)n$ for some $P \in \mathcal{P}$. Then by the union bound and since $|\mathcal{P}| \le 2^{\epsilon n}$ we obtain
\begin{align*}
	\prob{C} \le 2^{\epsilon n} \cdot 2 \cdot e^{-\frac{\delta^2n}{2}} \le 2^{\epsilon n + 1 - \frac{\delta^2}{2} n}.
\end{align*}
Taking $\epsilon =\delta^2/4$ we obtain that $\prob{C} <1$ for sufficiently large $n$. Therefore, there exists $\pi \in S_n$ such that $\cross{P, \pi} \ge (\frac{40}{81}  - \delta) n$, as required.

It remains to prove \eqref{eq:concentration}. Suppose that $|\Pi_0 \cap X| = \alpha n$ and $|\Pi_0 \cap Y| = \beta n$. Let the random variables $\mathcal{L}$  denote the number of $i \in [n]$ such that $x_i \in \Pi_0$ and $y_{\pi(i)} \in \Pi_1$ and $\mathcal{R}$ denote the number of $i \in [n]$ such that $x_i \in \Pi_1$ and $y_{\pi(i)} \in \Pi_0$.
Then $\cross{P, \pi} = \mathcal{L} + \mathcal{R}$.

Consider first the case that $\alpha = 1$. Then all variables in $X$ are in $\Pi_0$ and, since $P$ is strongly $(X\cup Y)$-balanced and $|X\cup Y|= 2n$, at least $\frac{8}{9}n$ of the $Y$-variables are in $\Pi_1$. It follows that for every $\pi$ we have $\cross{P, \Pi} \ge \frac{8}{9}n$ and $\prob{\cross{P, \pi} \le \frac{40}{81} n } = 0$ which proves (\ref{eq:concentration}) in this case. Reasoning analogously, shows that (\ref{eq:concentration}) is also true in the cases $\alpha = 0$, $\beta = 1$, and $\beta = 0$, respectively. So in the remainder of the proof we assume that $\alpha, \beta \in (0,1)$. 

Recall that $|X \cap \Pi_0| = \alpha n$, $|Y|=n$, and $|Y \cap \Pi_1| = (1- \beta) n$. Let $A:= \setcond{\pi(i)}{x_i \in \Pi_0}$. Since $\pi$ was chosen uniformly at random from $S_n$, $A$ is a uniformly at random chosen subset of $[n]$ of size $\alpha n$. So $Y^{A}:= \setcond{y_i}{i \in A}$ is a uniformly at random chosen subset of $Y$ of size $\alpha n$. Moreover, $\prob{\mathcal{L} = k} = \prob{|(Y \cap \Pi_1) \cap Y_A| = k}$. Therefore, $\mathcal{L}$ has the \emph{hypergeometric distribution} with parameters $n, \alpha n, (1-\beta)n$, see the preliminaries for a definition and some properties. In particular, (\ref{eq:hyper_expectation}) gives the expectation of $\mathcal L$ which is $\expect{\mathcal L} = (1-\beta) n \cdot \frac{\alpha n}{n} = (1 - \beta)\alpha n$. Similarly, since $|X \cap \Pi_1| = (1-\alpha)n$ and $|Y \cap \Pi_0| = \beta n$, we have that $\expect{\mathcal R} = (1-\alpha) \beta n$. Therefore, 
\begin{align}\label{eq:crossinglower}
	\expect{\cross{P, \pi}} = \expect{\mathcal L} + \expect{\mathcal R} = n(\alpha + \beta - 2\alpha \beta).
\end{align}
Moreover, $(\alpha + \beta)n = |\Pi_0 \cap (X \cup Y)|$, so $(\alpha + \beta) \in [\frac{8}{9}, \frac{10}{9}]$, since $P$ is a strongly $(X \cup Y)$-balanced partition and $|X \cup Y| = 2n$.  By simple calculus one can verify this (\ref{eq:crossinglower}) is minimised at both $\alpha = \beta = 4/9$ and $\alpha = \beta = 5/9$. Therefore,
$\expect{\cross{P, \pi}} \ge \frac{40}{81}n$.

To complete the proof we use that the hypergeometric distribution is exponentially concentrated around its mean. In detail, from (\ref{eq:hyper_tails}) we obtain that for all $t>0$:
\begin{align*}
\prob{\mathcal{L} \le \expect{\mathcal{L}} - t(1-\beta)n} &\le e^{-2t^2(1-\beta)n}  \\
\prob{\mathcal{R} \le \expect{\mathcal{R}} - t(1-\alpha)n} &\le e^{-2t^2(1-\alpha)n}.
\end{align*}
Setting $t = \frac{\delta}{2(1-\beta)}$ in the first inequality and $t = \frac{\delta}{2(1-\alpha)}$ in the second inequality we obtain
\begin{align*}
\prob{\mathcal{L} \le \expect{\mathcal{L}} - \frac{\delta}{2}n} &\le e^{-\frac{\delta^2}{2(1-\beta)}n} \le e^{-\frac{\delta^2n}{2}} \\
\prob{\mathcal{R} \le \expect{\mathcal{R}} - \frac{\delta}{2}n} &\le e^{-\frac{\delta^2}{2(1-\alpha)}n} \le e^{-\frac{\delta^2n}{2}}.
\end{align*}
Note that we may do this since $\alpha, \beta$ are constants lying in $(0,1)$ and as  $P$ is fixed.

Now suppose that $\cross{P, \pi} \le (\frac{40}{81}  - \delta)n \le \expect{\cross{P, \pi}} - \delta n$. Then since $\expect{\cross{P, \pi}} = \expect{\mathcal{L}} + \expect{\mathcal{R}}$ we must have that either $\mathcal{L} \le \expect{\mathcal{L}} - \delta/2$ or $\mathcal{R} \le \expect{\mathcal{R}} - \delta/2$. So by the union bound we obtain that
\[
\prob{\cross{P, \pi} \le \left(\frac{40}{81}  - \delta\right)n} \le 2 \cdot e^{-\frac{\delta^2n}{2}}. \qedhere
\]

\end{proof}

\section{Application to Probabilistic Databases} \label{ss:Prob-databases}

In this section, we strengthen a dichotomy result in probabilistic databases.

It is known that for self-join free CQs the hierarchical queries are exactly those that can be efficiently evaluated~\cite{DalviS04}. Interestingly, this dichotomy can be fully explained by a compilability result: Olteanu and Huang~\cite{OlteanuH08} have shown that the lineage of hierarchical queries can efficiently be compiled into {\OBDD}, a very restricted variant of {\dDNNF}. With Theorem~\ref{thm:lb_main}, we can show that for non-hierarchical queries lineages cannot even be compiled into the far more succinct {\dDNNF} format efficiently.

\begin{theorem}\label{thm:non-hierarchical}
Let $q$ be a self-join free non-hierarchical CQ. Then for every $n\in \mathbb N$, there is a database $D$ such that the lineage $L(q,D)$ of $q$ over $D$ is a {\DNF} of size $O(n^2)$ such that any {\dDNNF} representation has size $2^{\Omega(n)}$.
\end{theorem}
\begin{proof}
With Theorem~\ref{thm:lb_main}, the proof of Theorem~\ref{thm:probDB} is straightforward and follows along the lines of~\cite{DalviS04}.
Since $q$ is non-hierarchical, there are variables $x$ and $y$ of $q$ such that there are atoms $R'(x,y,\vec Z_1)$, $S'(x, \vec Z_2)$ and $T'(y, \vec Z_3)$ of $q$ where none of the $\vec Z_i$ contain $x$ or $y$. If there are several possible choices for these atoms, pick one for each of them arbitrarily.

We now construct a database $D$ on domain $[n]\cup \set{d}$ where $d$ is a dummy value not in $[n]$ as follows: we add for every atom $U(\vec Z)$ all facts $U(\vec a)$ that have in positions corresponding to $x$ and $y$ all possible values in $[n]$ and the value $d$ for all other variables. Clearly, the resulting database has at most $n^2$ facts for every atom of $q$, so overall the size of $D$ is $O(n^2)$. The query result $q(D)$ consists of exactly those assignments that map $x$ and $y$ to arbitrary values in $[n]$ and all other variables to $d$.

Now let $C$ be a $\dDNNF$ for the lineage $L(q, D)$. We construct a new circuit $C'$ by assigning all variables $x_{R(\vec{t})}$, with $R \not \in \set{R',S',T'}$, to $1$.
Assigning some of the variables in a $\dDNNF$ to particular values yields a $\dDNNF$ and does not increase the size~\cite{DarwicheM02}. Therefore, $C'$ is a {\dDNNF} with $|C'| \le |C|$. Moreover, $C'$ clearly computes the function
\begin{align*}
\bigvee_{i,j \in [n]} x_{R'(i,j, \vec d_1)} \land x_{S'(i, \vec d_2)} \land x_{T'(j, \vec d_3)},
\end{align*}
where the $\vec d_i$ are assignments mapping the variables in $\vec Z_i$ to $d$. So, up to renaming of variables, $C'$ computes the function $h_0^n$ and thus has size $2^{\Omega(n)}$ by Theorem~\ref{thm:lb_main}. The result follows since $|C'| \le |C|$.
\end{proof}

As a corollary, we get that {\OBDD} and {\dDNNF} have the same power in this setting, even though for general Boolean functions {\dDNNF} are known to be far more succinct~\cite{DarwicheM02}.

\begin{corollary}\label{thm:probDB}
Let $q$ be a self-join free CQ. The following statements are equivalent:
\begin{enumerate}
\item $q$ is hierarchical.
\item The lineage of $q$ on every database can be compiled into an {\OBDD} in polynomial time.
\item The lineage of $q$ on every database can be compiled into a {\dDNNF} in polynomial time.
\end{enumerate}
\end{corollary}

\begin{proof}
The implication from the first to the second item is from~\cite{OlteanuH08}. The implication from the second to the third item follows directly from the fact that every {\OBDD} can turned into an equivalent {\dDNNF} in linear time by a syntactic rewriting, see e.g.~\cite{DarwicheM02}. The implication from the third to the first item is Theorem~\ref{thm:non-hierarchical}.
\end{proof}

Let us stress that it is not very surprising that the equivalence in Corollary~\ref{thm:probDB} is true, and in fact it was already known to be true assuming $\mathsf{FP}\ne \mathsf{\#P}$. The main new result here is that we can show this unconditionally. Moreover, the conditional result did not rule out the existence of e.g.\! a quasi-polynomial time algorithm for compiling the lineage into a {\dDNNF}. Our unconditional lower bound is thus more fine-grained than existing results.

\begin{toappendix}
\section{Reliability} \label{ss:reliability}

Our results also yield insights into the \emph{(s,t)-reliability problem},
also called the two terminal network reliability problem. This is a classical problem in counting complexity first introduced by Valiant~\cite{valiant2026complexity} for which we show unconditional lower bounds in the {\dDNNF} `model of computation'. From the perspective of probabilistic databases, this problem corresponds to evaluating a reachability query over a tuple-independent probabilistic graph. This classical problem has continued to receive attention over the years, see e.g. \cite{DBLP:conf/isaac/Wolle02,DBLP:conf/icalp/0001024,DBLP:journals/corr/abs-2610-17887,DBLP:journals/tr/YehLK02}.

Now we formally introduce the problem. The input is a directed graph $G = (V,E)$, a probability $p_e \in [0,1]$ for each $e \in E$, and two vertices $s,t \in V$. Then we want to determine the probability that there is a path from $s$ to $t$ in $G$ given that each edge $e\in E$ is present independently with probability $p_e$. Formally, we define a path from $s$ to $t$ to be a sequence of edges  $(u_1,v_1),\dots, (u_{\ell},v_{\ell})$ such that $u_1 =  s$, $v_{\ell}= t$ and $v_i = u_{i+1}$ for all $i \in [t-1]$. Then the probability that a path occurs in $G$ is the product of $p_e$ over all edges of the path. 

Solving this problem reduces to a weighted model count on the function $\operatorname{Conn_{G,s,t}}$ which has inputs $v_e$ for $e \in E$ and which evaluates to $1$ if and only if there is a path $P$ from $s$ to $t$, such that $v_e = 1$ for every edge in the path. Thus, a natural way to solve this problem is to write $\operatorname{Conn_{G,s,t}}$ as a {\dDNNF} and then perform weighted model counting. Indeed, similar {\OBDD}-based approaches play a prominent role in the literature since the influential paper~\cite{kuo1999determining}.

Our results show that such an approach takes exponential time in general. 

\begin{theorem}\label{thm:directed}
	There is a directed acyclic graph $G = (V,E)$ such that any {\dDNNF} computing $\operatorname{Conn_{G,s,t}}$ has size $2^{\Omega(|V|)}$. Moreover, every path in $G$ has length at most three.
\end{theorem}

\begin{proof}
To see this consider the graph with vertex set $\set{s,t} \cup \{a_1, \dots, a_n\} \cup \{b_1,\dots, b_n\}$, with edges
\begin{itemize}
	\item $x_i := (s, a_i)$ for $i \in [n]$
	\item $z_{i,j} := (a_i, b_j)$ for $i,j \in [n]$, and 
	\item $y_i := (b_i, t)$ for $i \in [n]$.
\end{itemize} 
Then clearly $\operatorname{Conn_{G,s,t}} = h_0^n$ and so by Theorem~\ref{thm:lb_main}, every {\dDNNF} computing this function has size $2^{\Omega(n)}$. 
\end{proof}

Actually, we can also obtain the same result for the undirected version of the problem. 

\begin{theorem}
	There is a undirected graph $G = (V,E)$ such that any {\dDNNF} computing $\operatorname{Conn_{G,s,t}}$ has size $2^{\Omega(|V|)}$.
\end{theorem}

\begin{proof}
Take the undirected version of the graph $G$ from the proof of Theorem~\ref{thm:directed} above; abusing notation we also call this $G$. Now there are additional $(s,t)$-paths in $G$. For example, $(s,a_1)(a_1,b_2)(b_2,a_3)(a_3,b_4)(b_4,s)$. So we no longer have that  $\operatorname{Conn_{G,s,t}} = h_0^n$. However, we can still use the machinery of our lower bound to prove a {\dDNNF} lower bound on this function. Essentially, we just apply Lemma~\ref{lem:crossing}, reduce to the hardness of $\Int_n$ and apply Theorem~\ref{thm:lb_int}. 

In detail, suppose for a contradiction that $\operatorname{Conn_{G,s,t}}$ admits a {\dDNNF} of size $2^{\varepsilon n/2}$ for some constant $\varepsilon >0$. Then by Lemma~\ref{lem:lb_tech_stricter_balance} there exists a disjoint strongly $(X \cup Y)$-balanced rectangle cover $\mathcal P$ for $\operatorname{Conn_{G,s,t}}$ of size $2^{\epsilon n}$. Therefore, by Lemma~\ref{lem:crossing}, there exists a permutation $\pi \in S_n$ with $\cross{P, \pi} \ge 0.49n$ for all $P \in \mathcal{P}$. Now take $\operatorname{Conn_{G,s,t}}$ and set $z_{i,j} = 1$ if $j = \pi(i)$ and to $0$ otherwise, to form the function $\operatorname{Conn^{\pi}_{G,s,t}}$. Then it is easy to see that  this function is equal to $h_{\pi}^n$ from (\ref{eq:hnpi}) and the result follows by Theorem~\ref{thm:lb_int}.
\end{proof}
\end{toappendix}

\begin{acks}
The authors thank Frederic Koriche for his proof of Claim~\ref{clm:fred}. Moreover, they thank Antoine Amarilli and Mikaël Monet for helpful discussions.

Harry Vinall-Smeeth: Funded by the European Union (ERC, SymSim, 101054974). Views and opinions expressed
are those of the author(s) and do not necessarily reflect those of the European Union or the ERC.
Neither the European Union nor the granting authority can be held responsible for them.
\end{acks}

\bibliography{biblio}

\end{document}